%% file: main.tex
\documentclass[letterpaper]{article}
\usepackage{prepr}
\input{_format}
\usepackage{tabularx}
\usepackage{booktabs}
\title{An Agent-Based Pipeline for Generating BDD Test Scenarios}

\author{
\PREPauthor{Lucas Alois Griesser}{University of Innsbruck, Department of Computer Science}{lucas.griesser@student.uibk.ac.at}
\PREPauthor{Michael Prokop}{University of Innsbruck, Department of Computer Science}{michael.prokop@student.uibk.ac.at}
\PREPauthor{Zoe Pfister}{University of Innsbruck, Department of Computer Science}{zoe.pfister@uibk.ac.at}
\PREPauthor{Stefan Biffl}{Technische Universit\"at Wien, Institute of Information Systems Engineering}{stefan.biffl@tuwien.ac.at}
\PREPauthor{Michael Vierhauser}{University of Innsbruck, Department of Computer Science}{Michael.Vierhauser@uibk.ac.at}
}

\setvenue{\textbf{49th Int'l Conference on Software Engineering - AGENT 2027 Workshop}}
\setvenueone{the \textbf{49th Int'l Conference on Software Engineering - \newline International Workshop on Agentic Engineering (AGENT 2027)}}
\setyear{2027}
\setdoi{n/a}

\hypersetup{
  pdftitle={Getting It Done or Learning to Do It? How Programming Students Navigate Generative AI},
  pdfauthor={Michael Vierhauser, Iris Groher, Gordon Fraser},
  pdfsubject={Preprint -- accepted at ICSE SEET 2027},
  pdfkeywords={Computer Science Education, AI-Supported Learning, Programming Education}
}
\definecolor{darkteal}{RGB}{0,90,90}
\definecolor{backgroundcolor}{rgb}{0.95, 0.95, 0.95}
\newcommand{\acro}{\textsc{Aeriscalus}\xspace}
\newcommand{\fs}{Formula Student\xspace}
\newcommand{\citetab}[1]{Table~\ref{tab:#1}}

\lstdefinelanguage{Gherkin}{
  morekeywords={Feature,Scenario,Background,Given,When,Then,And,But},
  sensitive=true,
  morecomment=[l]{\#},
  commentstyle=\color{gray}\itshape,
  keywordstyle=\color{blue!60!black}\bfseries,
    moredelim=*[l][\color{darkteal}]{@},
}

\lstdefinestyle{LangiumReqStyle}{
    backgroundcolor=\color{backgroundcolor},
    basicstyle=\ttfamily\footnotesize,
    keywordstyle=\color{keywordcolor}\bfseries,
    commentstyle=\color{commentcolor}\itshape,
    stringstyle=\color{stringcolor},
    numbers=left,
    numberstyle=\tiny,
    numbersep=5pt,
    showspaces=false,
    showstringspaces=false,
    showtabs=false,
    tabsize=1,
    captionpos=b,
    breaklines=true,
    frame=single,
    xleftmargin=8pt,
}
\usepackage{tikz}
\usetikzlibrary{arrows.meta,positioning,fit,backgrounds,calc,shapes.geometric}

\begin{document}
\pagestyle{custom}
\maketitle

\input{sections/00_abstract}


\input{sections/01_introduction}
\input{sections/02_motivation}
\input{sections/03_framework}
\input{sections/04_evaluation}
\input{sections/05_discussion}
\input{sections/06_relwork}

 \input{sections/07_conclusion}

 \input{sections/08_acknowledgements}
\clearpage
\balance

\bibliographystyle{abbrvurl}
\bibliography{refs}

\end{document}

%% file: _format.tex
\usepackage{amsmath,amsfonts} 
\usepackage{url}
\usepackage{booktabs} 
\usepackage{graphicx}
\usepackage{textcomp}
\usepackage{xcolor}
\usepackage{xspace}
\usepackage{hyperref}
\usepackage{balance}
\usepackage{colortbl}
\usepackage{tabularx}
\usepackage{tabulary}
\usepackage{booktabs}
\usepackage{multicol}
\usepackage{multirow}
\usepackage{rotating}
\usepackage{caption}
\usepackage{subcaption}
\usepackage[export]{adjustbox}
\usepackage{tabularx}
\usepackage{tikz}
\usepackage{float}
\usepackage[shortlabels]{enumitem}
\usepackage[most]{tcolorbox}
\usepackage{xparse}
\usepackage{etoolbox}
\usepackage{xurl}

\definecolor{commentGreen}{RGB}{128,127,41}
\definecolor{stringGreen}{RGB}{0,127,38}
\definecolor{keywordRed}{RGB}{151,0,11}
\definecolor{typePurple}{RGB}{128,3,82}
\definecolor{variableBlue}{RGB}{0,0,255}
\definecolor{annotationRed}{RGB}{198,4,38}
\definecolor{annotationBlue}{RGB}{32,21,223}

\definecolor{01gen}{RGB}{245,245,245}
\definecolor{02los}{RGB}{213,232,212}
\definecolor{03act}{RGB}{225,213,231}
\definecolor{04ref}{RGB}{218,232,252}
\definecolor{05misc}{RGB}{255,242,204}

\newenvironment{keywords}[1]
{
  \par\noindent\textbf{Keywords: }%
  \@keywords#1,\@nil
  \par
}{}

\def\@keywords#1,#2\@nil{%
  #1%
  \if\relax\detokenize{#2}\relax
  \else
    ~\textbullet~%
    \@keywords#2\@nil
  \fi
}

\newtcolorbox[auto counter]{reqbox}[1]{title={\bfseries #1},
  coltitle=white, 
  leftrule=0.25mm,
  rightrule=0.25mm,
  bottomrule=0.25mm,
  toprule=0.25mm,
  colframe=white!45!black, boxsep=2pt,left=4pt,right=4pt,top=3pt,bottom=3pt,  sharpish corners}

  \definecolor{recframe}{HTML}{1F6F78}
\newcommand{\rectagline}[1]{%
  \if\relax\detokenize{#1}\relax\else
    {\centering\itshape\color{recframe!80!black}#1\par}%
    \vspace{2pt}{\color{recframe!35!white}\hrule height 0.4pt}\vspace{3pt}%
  \fi}
\newtcolorbox[auto counter]{recbox}[2][]{title={\bfseries Recommendations: #2},
  drop shadow={black!01!white},
  coltitle=white,
  colframe=recframe,
  colback=recframe!6!white,
  leftrule=1.2mm,
  rightrule=0.25mm,
  bottomrule=0.25mm,
  toprule=0.25mm,
  boxsep=2pt,left=4pt,right=4pt,top=3pt,bottom=3pt,
  parbox=false,
  before upper={\setlength{\parindent}{0pt}\setlength{\parskip}{3pt}\small\rectagline{#1}},
  sharpish corners}

%% file: sections/00_abstract.tex
\begin{abstract}
Testing small Uncrewed Aerial Systems (sUAS) before deployment requires covering a wide range of operational scenarios, diverse hardware, and environmental conditions. Creating such a test suite often requires extensive domain knowledge, and authoring scenarios grounded in real failure modes does not scale when done manually. Large language models (LLMs) offer an opportunity to scale test scenario authoring. 
However, while single-shot LLM generation scales authoring, it provides no evidence. Parameters and incident references in generated
scenarios do not trace to a reliable source.
To address this, we present \acro, a generator-critic architecture in which an automated critic reviews scenario drafts against retrieved rules, specifications, and documented incidents, and a mandatory human gate is intended to decide on domain plausibility and validity.
We evaluate the automated part of \acro on 40 benchmark prompts with the human gate auto-approved, comparing it with single-shot generation, showing that it improves Gherkin syntax and ISO~29119 structural compliance over a naive single-shot prompt (Holm-adjusted $p<0.001$).
An LLM judge rates on average 55\% of a scenario's factual claims as agreeing with the retrieved context. 
In a two-run replication with condensed agent prompts, however, an instruction-optimized single-shot prompt reaches comparable syntax and ISO scores, and the critic yields no detectable improvement. 
Porting \acro to \textit{Formula Student} technical scrutineering preserved its workflow topology and routing, suggesting that the approach can be adapted to other domains with reasonable effort. 
\end{abstract}

%% file: sections/01_introduction.tex
\section{Introduction}
\label{sec:introduction}

Combining (semi-)autonomous decision-making with real-world physical actions considerably raises the impact of failures, which may involve software-related bugs, hardware-related malfunctions, or both~\cite{Vierhauser_2021a}. 
This is exacerbated in Cyber-Physical Systems (CPS) that operate in increasingly complex scenarios and with growing autonomy, from drones used for rescue missions to robots executing tasks on factory floors~\cite{Darvish_2018,boonyard_firefighting_2025}. 
Failures introduced in such CPS can endanger physical infrastructure and human health. 
For instance, a drone blown off course by strong wind gusts may drift into a restricted area or collide with nearby infrastructure. 
In 2017, a DJI Phantom~4 drone flown beyond visual line of sight collided with a U.S. Army helicopter~\cite{NTSB2017statenisland}. 
Testing small Uncrewed Aerial Systems (sUAS), commonly referred to as \textit{drones}, therefore requires test suites that cover a wide range of risks, such as sensor failures, battery depletion, adverse weather, and loss of communication. Risks missed during testing introduce safety hazards to the mission in the field~\cite{NTSB,FAA2025accidents}.


Various approaches have been proposed for specifying test scenarios, from formal, model-based notations~\cite{Sartaj2024} to free-form natural language. 
One such approach is \textit{Behavior-Driven Development} (BDD), which describes system behavior through concrete examples written in \textit{Gherkin}, a structured natural language~\cite{Gherkin2024spec}.
Gherkin scenarios are accessible to non-programmers such as domain experts while also supporting test execution~\cite{smart2023bdd}, which makes BDD a natural fit for sUAS testing. 
In our ongoing work, we have applied Gherkin to structured drone field tests~\cite{Vierhauser_2024}. 
In practice, sUAS testing is rarely simulation or field testing alone, but a progression from one to the other, ideally specified through a single, shared scenario representation.

However, creating a ``good'' scenario suite that is both broad and grounded in real operational risks remains a nontrivial, labor-intensive task requiring domain expertise~\cite{Sartaj2024}. 
Large language models (LLMs) and AI agents can help consolidate incident reports, technical specifications, prior test scenarios, and regulatory rules. LLM-generated acceptance tests have shown promising results, with few-shot prompting reducing Gherkin syntax errors~\cite{Karpurapu2024}, and most generated tests rated helpful by practitioners~\cite{Ferreira2025}.
Yet single-shot LLM generation is not fully suitable for safety-critical test design, as generated tests may look valid but contain made-up sensor capabilities, implausible parameter values, or invented incident references~\cite{Huang2025hallucination}. 
Further, nothing traces a generated scenario or parameter back to its source. Ideally, each condition in a scenario (e.g., wind speed or a degraded GPS signal) maps to a domain concept that matches a cause or effect condition in a documented incident report, grounding the scenario in real operational risks.

Our goal is to generate BDD scenarios that are (i) grounded in documented incidents and technical specifications, and (ii) structurally checkable against standards such as ISO~29119~\cite{ISO29119}.
To achieve this goal, we present \acro, a two-agent architecture that reorganizes scenario generation, validation, and knowledge access around two design decisions (cf.~\citefig{architecture}). 
First, a \emph{double-loop} validation workflow, separating mechanical and semantic review: a critic agent checks syntax, parameter ranges, and standard compliance in an \emph{inner loop}, while a human reviewer in the \emph{outer loop} is tasked with judging domain plausibility. 
Second, knowledge access is declared as \emph{Model Context Protocol (MCP)}~\cite{Anthropic2024mcp} tools, intended to decouple the agents from their knowledge so that \acro can be adapted to a range of domains.

The contributions of this paper are:
\begin{itemize}[leftmargin=*]
  \item An agent architecture for BDD scenario generation separating knowledge access from generation and validation and pairs an automated critic (inner loop) with a mandatory human gate (outer loop). We evaluate only the automated part, with the human gate and the MCP boundary implemented
  but not yet evaluated.
  \item An evaluation of the automated part against a naive and an instruction-optimized prompt, with an ablation, a two-run replication.
    \item An oracle-based audit of the critic, which raises parameter issues about as often with as without a checker-found problem.
  \item A proof-of-concept port to \textit{\fs} technical scrutineering, a domain that, like sUAS testing, requires answers traceable to their sources~\cite{FSG2026rules}.
\end{itemize}

The remainder of this paper is structured as follows: 
In \citesec{background} we introduce a motivating example and background on sUAS testing and BDD.
In \citesec{approach}, we present the \acro framework, and in \citesec{eval} our evaluation. 
We discuss results and findings, threats to validity, and related work in Sections~\ref{sec:discussion} and~\ref{sec:relwork} and conclude with \citesec{conclusion}.

%% file: sections/02_motivation.tex
\section{Background and Motivating Example}
\label{sec:background}

This section introduces a motivating example and background on sUAS testing
and BDD.

\textbf{Motivating Example.} sUAS have moved beyond remote-controlled flights towards increasingly autonomous platforms for infrastructure inspection, agriculture, and emergency response, widening the range of situations that test scenarios must cover. 
Consider a tester who prepares navigation-related tests for a delivery drone, to be executed first in simulation, and later partly on the actual hardware.
Without a systematic way to access documented failures, the tester relies on checklists, personal experience, or default parameters.
Public incident databases~\cite{NTSB,UKAAIB} document, for instance, a GPS-compass error on an automated flight after which the drone drifted with the wind into a house~\cite{AAIB2020m600}. 
A test suite created solely from memory can cover each factor in isolation, but may miss \emph{combinations of factors} that caused a real incident. To validate a scenario derived from this incident, a domain expert needs the scenario details (a compass error and a wind speed), map them to domain concepts (compass failure, wind drift), and understand the potential effect (drift into a building).

An LLM can produce ready-to-execute scenarios faster, with plausible sensor data or wind speeds, but such values may be hallucinated~\cite{Huang2025hallucination} and carry no trace to their origin. Without a known documented source, a scenario may trace back to an incident that does not exist, giving a false impression of coverage.  ``Better prompts'' alone, therefore, do not suffice. Instead, each generated claim needs a link to a retrievable source against which it can be checked.

\textbf{Drone Testing and BDD.}  sUAS test scenarios are typically executed in two modes: 
\emph{simulation} and \emph{in the field}~\cite{agrawal2024coupled}. \emph{In simulation}, environmental conditions and failures can be executed systematically and at scale in a safe 
environment~\cite{Shah2018airsim}. However, simulators only approximate the real world, so behavior observed in simulation does not always transfer to real hardware~\cite{salvato2021crossing}.
\emph{In the field}, a human tester needs to follow the same (or nearly the same) scenario under additional safety constraints~\cite{Vierhauser_2024}. 
A scenario representation must thus be precise enough to drive a simulator, readable enough to guide a tester step by step, and simulator-, tool-, and approach-agnostic.

BDD meets these needs by specifying system behavior through concrete, executable examples on which developers, testers, and domain experts can agree~\cite{smart2023bdd}. 
The \textit{Gherkin} language~\cite{Gherkin2024spec} expresses each scenario as 
\texttt{Given} (pre-conditions), 
\texttt{When} (an action or event), and 
\texttt{Then} (post-conditions of the expected outcome) steps (cf. lower part of \citefig{example}).
Because Gherkin only prescribes the structure, but not the content of the steps, it leaves open where the conditions and parameters of a scenario come from, and whether they can be traced to evidence. Generating scenarios that are both well-formed and evidence-based is therefore the main problem we address.

%% file: sections/03_framework.tex
\section{The \acro Framework}
\label{sec:approach}

Sections~\ref{sec:introduction} and~\ref{sec:background} describe three gaps in single-shot scenario generation: (1) Nothing checks a draft before a human sees it, (2) nothing ties a generated claim to its source, and (3) nothing steers generation towards diverse combinations of hazard factors. 
Our \acro framework is designed to address the first two gaps (for the third, the critic only has a diversity category, whose effect we did not evaluate) with 
(i) a \emph{double-loop} validation workflow that adds an automated check by an LLM critic before human review, and 
(ii) retrieval from four separately indexed knowledge collections, exposed as MCP tools, intended to decouple the agents from the knowledge they draw on (cf.~\citefig{architecture}).

\begin{figure}[t]
  \centering
  \input{figures/architecture}
  \caption{Overview of \acro: a Generator drafts Gherkin from retrieved context, an Auto-Critic checks each draft in an inner loop (red, at most three passes),  and a human reviewer decides in an outer loop (blue).}
  \label{fig:architecture}
  \vspace{-1em}
\end{figure}
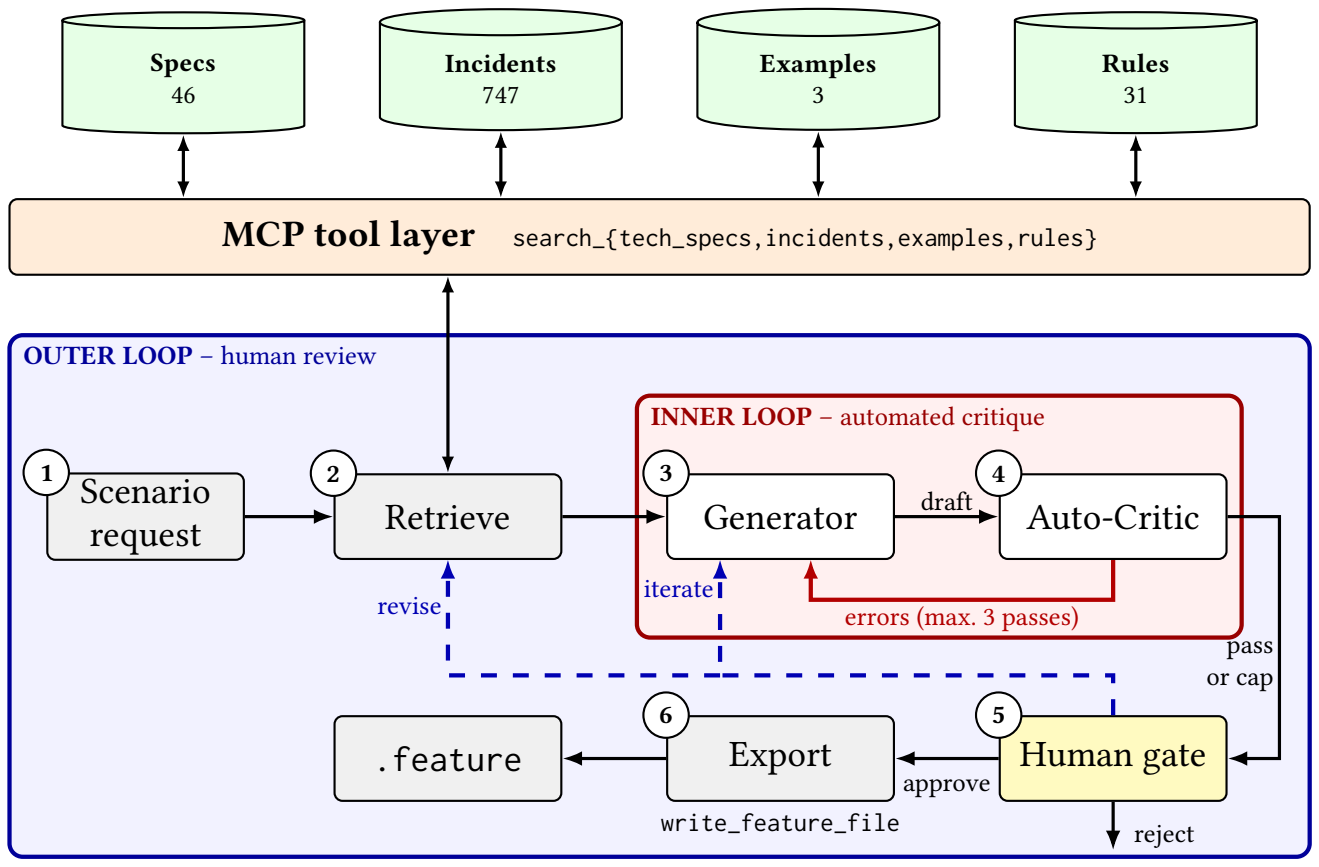

\subsection{Double-Loop Validation}\label{sec:doubleloop}
Single-shot generation leaves error detection to a human reviewer, which is time-consuming and merely shifts human effort from scenario authoring to draft checking. 
Prior work introduced self-critique techniques~\cite{Madaan2023selfrefine,Shinn2023reflexion}. 
However, a model critiquing its own output lacks an external reference and cannot reliably correct its own reasoning~\cite{Huang2024selfcorrect}. 
\acro therefore separates review concerns into an inner and an outer loop with complementary competences.

The \textbf{inner loop} (cf.~\citefig{architecture}) runs an Auto-Critic that reviews a draft against seven categories, ranging from syntax rules to specific domain knowledge. This includes Gherkin syntax,  ISO~29119 structural compliance, style,  completeness, parameter validity, physical plausibility, and diversity.
It returns a structured report listing each issue found and its severity, and marks the draft as passed if it finds no error-severity issues. Otherwise, the Generator writes a new draft with the report injected into its prompt. A draft reaches the human gate once it passes the critic, or after at most three critic passes, in which case the remaining issues are shown to the reviewer.

The \textbf{outer loop} is a human gate, implemented as a workflow interrupt. The execution suspends, and the session resumes only on an explicit decision presenting a scenario draft and the report of the critique agent to the reviewer. They can then decide to  \emph{approve}, \emph{iterate} (regenerate from the same evidence), \emph{revise} (with comments appended to the query), or \emph{reject} the draft. 
By design, human review is mandatory, unlike the optional override in other approaches~\cite{Wu2023autogen}.


\subsection{Separately Indexed Knowledge Collections}

Grounding distinguishes a plausible scenario from a defensible one, and what a scenario must be grounded \emph{in} differs by agent role. The Generator needs facts to build a scenario from, whereas the Auto-Critic needs rules to check it against. 
\acro therefore relies on four collections of information (cf. \citefig{architecture}):
(i) \emph{technical specifications} (46 chunks) of two airframes and the \textit{AirSim} simulator~\cite{Shah2018airsim}; 
(ii) \emph{incident reports} (747 chunks) including 715 retrieved from three public databases~\cite{NTSB,FAA2025accidents,UKAAIB};
(iii) three \emph{example} scenarios; and 
(iv) \emph{rules} (31 chunks) derived from ISO~29119~\cite{ISO29119}, ISO~\mbox{21384-3}~\cite{ISO21384}, and EU Regulation 2019/947~\cite{EU2019947}. 
Specifications are chunked by section, incidents by paragraph, examples by scenario, and rules into fixed 300-character windows.

Only the incident reports were available ready to use, with retrieved reports supplemented by eight short fallback narratives (32 chunks) supplied when the Aviation Safety Reporting System~\cite{NASAASRS} returned no reports (present in 27 of the 40 retrieved contexts; their provenance could not be established from the available records). 
The generator uses the specifications, incidents, and examples, and the Auto-Critic uses the rules. 
In the implementation, however, one retrieval is run per outer-loop pass, and its results go to both agents, so the Auto-Critic sees everything the Generator sees except the examples. No rule decides which collection prevails if they conflict. 

\subsection{Knowledge Access via MCP}

Knowledge access is handled through the \textit{Model Context Protocol} (MCP)~\cite{Anthropic2024mcp}, with one dedicated search tool per collection (\texttt{search\_tech\_specs}, \texttt{search\_incidents}, \texttt{search\_examples}, \texttt{search\_rules}), and additional tools for incident acquisition and for writing feature files. 
Each search tool returns scored results with source metadata and hides the embedding model and vector store behind it. 
The tools are registered on \textit{FastMCP} servers that can also run standalone, but the workflow imports and calls them directly as Python functions in its own process, so that no evaluated call crosses the MCP boundary.

\subsection{Applying the Framework}
\label{sec:apply}

A run is executed in six steps (cf.~\citefig{architecture}). 
A tester (1) submits a free-text scenario request, naming the risk and the airframe to be tested. 
The retrieval component then (2) calls the four \texttt{search\_*} tools with the request text and passes the results to the Generator and, without the examples, to the Auto-Critic.
 The \textit{Generator} agent (3) drafts a \textit{Gherkin} scenario from this context, and the Auto-Critic agent (4) checks the scenario in at most three critic passes (cf. \citesec{doubleloop}, inner loop).
 The \textit{human} reviewer (5) approves the draft, requests a new one from the same evidence (\emph{iterate}) or from new retrieval (\emph{revise}), or rejects it.
Finally, (6) for an approved scenario, a Gherkin feature file is generated.
A rejected draft ends the run without an exported feature file.

\citefig{example} shows two outputs from the evaluation (cf.~\citesec{eval}), for different prompts. 
 The baseline single-shot output and the output created using \acro. 
The latter contains a metadata header and Generator-written tags, naming the airframe and an incident report (which the model itself calls a general reference). 
The 12\,m/s wind limit, for example, appears in the context returned by \texttt{search\_tech\_specs}, so the value is traceable to that context. The two-second and ten-meter limits, however, occur in neither the request nor the context.

\begin{figure}[t]
  \centering
  \input{figures/example}
  \vspace{-0.5em}
  \caption{Excerpt of two archived evaluation outputs. Top: the single-shot baseline on prompt C3-01, which the parser rejects, scoring 0 on all eight M1 criteria. Bottom: \acro on prompt C1-01 ($\text{M1}=1.0$) with tags and steps.}
  \label{fig:example}
  \vspace{-1.5em}
\end{figure}

%% file: figures/architecture.tex
\begin{tikzpicture}[
  font=\scriptsize, x=1mm, y=1mm,
  box/.style={draw,rounded corners=1.5pt,align=center,inner sep=1pt,font=\scriptsize,
              minimum height=5.6mm,minimum width=15mm},
  agent/.style={box,fill=white},
  proc/.style={box,fill=black!6},
  human/.style={box,fill=yellow!30},
  kb/.style={cylinder,shape border rotate=90,aspect=0.22,draw,align=center,
             minimum width=16mm,minimum height=8mm,inner sep=0.6pt,font=\tiny,fill=green!10},
  fl/.style={-{Latex[length=1.3mm]},semithick},
  bi/.style={{Latex[length=1.1mm]}-{Latex[length=1.1mm]},semithick},
  inner/.style={-{Latex[length=1.3mm]},thick,red!70!black},
  outer/.style={-{Latex[length=1.3mm]},thick,dashed,blue!70!black},
  stepno/.style={circle,draw,fill=white,font=\tiny\bfseries,inner sep=0pt,minimum size=3mm},
  lbl/.style={font=\tiny,inner sep=0.8pt},
  layer/.style={font=\tiny\bfseries,inner sep=1pt,anchor=north west},
]

\node[kb] (spec) at (10.5,6) {\textbf{Specs}\\46};
\node[kb] (inc)  at (31.5,6) {\textbf{Incidents}\\747};
\node[kb] (exm)  at (52.5,6) {\textbf{Examples}\\3};
\node[kb] (rul)  at (73.5,6) {\textbf{Rules}\\31};

\node[draw,rounded corners=1.5pt,fill=orange!15,minimum width=86mm,minimum height=5mm,
      inner sep=1pt] (mcp) at (42,-4.5)
      {\textbf{MCP tool layer}\quad\tiny\texttt{search\_\{tech\_specs,incidents,examples,rules\}}};
\foreach \n in {spec,inc,exm,rul} \draw[bi] (\n.south) -- (\n |- mcp.north);

\draw[rounded corners=2.5pt,fill=blue!5,draw=blue!60!black,thick] (-1,-11) rectangle (85,-45.5);
\node[layer,text=blue!60!black] at (-0.5,-11.3) {OUTER LOOP \textmd{-- human review}};

\draw[rounded corners=2.5pt,fill=red!6,draw=red!60!black,thick] (40.5,-15) rectangle (80.5,-31);
\node[layer,text=red!60!black] at (41,-15.3) {INNER LOOP \textmd{-- automated critique}};

\node[proc]  (req) at ( 8,-23) [minimum width=13mm] {Scenario\\request};
\node[proc]  (ret) at (28,-23) {Retrieve};
\node[agent] (gen) at (50,-23) {Generator};
\node[agent] (cri) at (72,-23) {Auto-Critic};
\draw[fl] (req) -- (ret);
\draw[fl] (ret) -- (gen);
\draw[fl] (gen) -- node[lbl,above]{draft} (cri);
\draw[bi] (ret.north) -- (ret |- mcp.south);

\draw[inner] (cri.south) -- (72,-28.5) -- node[lbl,below,text=red!70!black]{errors (max.\ 3 passes)}
      (52,-28.5) -- (52,-25.8);

\node[human] (hum) at (72,-39) {Human gate};
\node[proc]  (exp) at (50,-39) {Export};
\node[proc]  (out) at (28,-39) {\texttt{.feature}};
\draw[fl] (cri.east) -- (83,-23) -- node[lbl,left,pos=0.62,align=right]{pass\\or cap} (83,-39) -- (hum.east);
\draw[fl] (hum) -- node[lbl,below,yshift=-1.0mm]{approve} (exp);;
\draw[fl] (exp) -- (out);
\node[lbl,below=0.4mm of exp] {\texttt{write\_feature\_file}};
\draw[fl] (hum.south) -- ++(0,-3.2) node[lbl,right,pos=0.7,xshift=1mm]{reject};
\draw[outer] (hum.north) -- (72,-33.5) -- (46,-33.5)
      -- node[lbl,left,pos=0.75,text=blue!70!black]{iterate} (46,-25.8);
\draw[outer] (46,-33.5) -- (28,-33.5)
      -- node[lbl,left,pos=0.6,text=blue!70!black]{revise} (28,-25.8);

\foreach \n/\k in {req/1,ret/2,gen/3,cri/4,hum/5,exp/6}
  \node[stepno] at (\n.north west) {\k};
\end{tikzpicture}

%% file: figures/example.tex
\begin{lstlisting}[style=LangiumReqStyle,language=Gherkin,numbers=none,
                   basicstyle=\ttfamily\scriptsize,frame=single,
                   xleftmargin=2pt,framexleftmargin=2pt]
--- baseline, prompt C3-01: lines 1 and 7 ----------------
Okay, here are Gherkin (.feature) test scenarios for a bird
strike test on the DJI Air 3S drone.
**Feature: Bird Strike Resilience for DJI Air 3S**
   -> rejected by the parser; all eight M1 criteria score 0
--- AERISCALUS, prompt C1-01 ------------------------------
# Inner iterations: 1
# Critic score: 1.00
@drone_model:DJI Air 3S
@mission_type:environmental_stress
@source:AAIB-2022-04-07 # General reference [...]
Feature: DJI Air 3S High Wind Performance
  Scenario: Exceeding Max Wind Resistance During Hover
    Given the wind speed is 11 m/s from 270 degrees # Below Max Wind Resistance (12 m/s)
    When the wind speed suddenly increases to 13 m/s from 270 degrees # Exceeds Max Wind Resistance (12 m/s)
    Then a "High Wind Warning" should be issued to the operator within 2 seconds
    And the drone's lateral drift should not exceed 10 meters within 10 seconds
\end{lstlisting}

%% file: sections/04_evaluation.tex
\section{Experimental Validation}
\label{sec:eval}

To evaluate our \acro framework, we investigate whether its automated part improves BDD scenario quality over single-shot generation (RQ1), what its components contribute (RQ2), and what adapting it to a second domain requires (RQ3). The human gate and the MCP boundary are not evaluated.
We define the following three research questions:

\begin{itemize}[leftmargin=*]
    \item \textbf{RQ1:} \emph{Does the automated part of \acro (retrieval, Generator, Auto-Critic) produce BDD scenarios of higher syntactic and structural quality than single-shot LLM generation?}\newline
    To answer RQ1, we compare the full pipeline with single-shot generation by the same model on scenario quality and measure grounding and traceability.
    \item \textbf{RQ2:} \emph{What do retrieval grounding and the Auto-Critic contribute to scenario quality?}\newline
          For RQ2, we run an ablation that adds retrieval and then the Auto-Critic to the baseline, and a replication with an instruction-optimized prompt as a stronger baseline.
    \item \textbf{RQ3:} \emph{What does applying \acro to a different domain require, and can its orchestration code be reused unchanged?} \newline
    We port \acro to \textit{\fs} technical scrutineering and report which components were reused, which had to be adapted or replaced, and why.
\end{itemize}

\subsection{Setup}
\label{sec:setup}

\textbf{Dataset:} Our benchmark contains 40 scenario-authoring prompts, ten in each of four sUAS risk categories: weather, sensor and communication failure, obstacle avoidance, and mission and battery management. The authors wrote the prompts and derived the four categories from the failure modes in the incident collection. No prompt names a report, but the retriever searches the same collection, which may favor M4 and M6.
Each prompt requests a scenario for one of two airframes (DJI Air 3S or DJI Inspire 3, 20 prompts each) at one of three levels of detail: a one-line request such as ``Test DJI Air 3S behavior in 13 m/s wind.'' (16 prompts), a short description (14), or a detailed specification (10). Each prompt is run by both the baseline and the full system (defined below), so comparisons are paired by prompt.

\textbf{Metrics:} The \emph{baseline} sends the request to the same model as a single message with a one-sentence instruction to write Gherkin scenarios, without the Generator's system prompt, retrieval, critic, or MCP tools.
The \emph{full system} is \acro with the human gate auto-approved, so iteration counts describe the inner loop only.
 Since no reference corpus of incident-derived BDD scenarios exists, we use six reference-free metrics: Gherkin syntax (M1; 8~binary criteria, official parser), parameter plausibility (M2; fixed ranges), ISO~29119 structural compliance (M3; 10~binary criteria), retrieval grounding (M4; share of factual claims verifiable in the retrieved context), iteration efficiency (M5), and incident traceability (M6; a judged match with a documented incident pattern). An LLM judge scores M3, M4, and M6; no human has validated these scores.
 
 \textbf{Models:} For the evaluation we use \texttt{\small gemini-2.5-flash}~\cite{Comanici2025gemini} as generator and critic and \texttt{\small gemini-2.5-pro} as judge, all at temperature~0 and with thinking settings left at the API defaults. 

\textbf{Analysis:} We use Wilcoxon signed-rank tests (paired differences were non-normal per Shapiro-Wilk for M1--M3, all $p<0.001$) with Holm--Bonferroni correction and report $d_z$ as effect size. Because M4 and M6 are undefined without retrieved context, the baseline is assigned zero on both instead of being measured (none of the 40 baseline outputs names an incident report). They therefore show a capability contrast, not an improvement, and, as in our original analysis, are excluded from the significance tests.


\input{sections/04_RQ1}
\input{sections/04_RQ2}
\input{sections/04_RQ3}

%% file: sections/04_RQ1.tex
\subsection{RQ1: Scenario Quality, Grounding, and Traceability}

\input{tables/main_results}


\citetab{main} shows the results of the evaluation. ISO~29119 structural compliance rises by 8.3, and Gherkin syntax by 37.8~percentage points (pp) ($d_z=0.70$ and $0.79$), both significant (Holm-adjusted $p=2.2\times10^{-4}$ each).
Parameter plausibility does not change noticeably ($-0.018$, 95\,\% CI $[-0.051, 0.016]$). 
Since scenarios without a checkable value are excluded (10 baseline, 1 \acro), this indicates that the values the baseline states are in range, not that it is equally specific. The judge rates, on average, 0.550 of a scenario's claims as grounded in the retrieved context and 26 of 40 scenarios (0.650) as traceable to a retrieved incident.

\textbf{Format effects in M1:}
Much of the 37.8~pp M1 improvement reflects output format rather than scenario quality.
Sixteen of the 40 baseline outputs are rejected outright by the strict parser because of
Markdown fences, conversational preambles, or horizontal rules, and a file that does not parse scores zero on all eight criteria; \acro produces one such file. A post-cleanup of fences, emphasis, and surrounding prose in both conditions still leaves 11 baseline files unparseable and a 25.3~pp gain (unadjusted $p=0.002$). \emph{Conditional on parsing},
the two conditions score 0.938 and 0.965, a difference of 2.7~pp. 

\textbf{Grounding and traceability:}
M4 measures agreement with the retrieved context, not truth. A true claim absent from the retrieved context counts as ungrounded. M6 is weaker than a resolved citation: besides an incident pattern, it requires only one of an identifiable report, matching conditions, or a matching failure mode, and the last is almost always met here. The judge marked a report as identifiable for 25 of the 26, mostly from the context; only 7 of the 40 scenarios tag a retrieved incident report. M4 is similar with and without fallback narratives (0.542 vs.\ 0.566; 27 vs.\ 13 contexts, different prompts), but for at least 8 of the 26 traceable scenarios the judge matches the incident pattern only to such a narrative.
Interestingly, the inner loop rarely iterates (M5): 87.5\,\% of scenarios pass the Auto-Critic on the first attempt (mean 1.15 iterations), and mean generation time is 30.5\,s.

\textbf{Judge dependence:}
Re-scoring 20 prompts (the first five from each risk category) with a second judge (\texttt{gpt-4o}) gives, on the full system's scenarios, Pearson $r=0.38$ on M3 (means 0.89 vs.\ 0.99) and $\kappa=0.24$ on M6 (0.65 vs.\ 0.20 rated traceable), so these levels shift with the judge. On M4, \texttt{gpt-4o} found no claims in 4 scenarios, and on the other 16 the judges rank scenarios alike ($r=0.71$; $r=-0.011$ over all 20 with those 4 scored zero) but differ in level (0.47 vs.\ 0.62). Neither 0.550 nor 0.650 is calibrated.

\noindent\textbf{Answering RQ1,} the automated part of \acro achieved significantly higher ISO~29119 structural compliance (+8.3~pp) and Gherkin syntax (+37.8~pp) than single-shot generation. However,  much of the syntax gain reflects output format rather than scenario quality. It also grounds scenarios in retrieved context and makes incident traceability possible, which the baseline cannot provide, but these judge-scored levels are not calibrated.


%% file: tables/main_results.tex
\begin{table}[t]
\caption{Primary sUAS evaluation ($n=40$ paired prompts) and component ablation
($n=20$, different model family). M1--M3: Wilcoxon signed-rank, Holm-corrected.
M4 and M6 are undefined without a retrieved context; the baseline is assigned 0
rather than measured, shown as (0); no difference, interval or effect size is tabulated.}
\label{tab:main}
\centering\scriptsize
\setlength{\tabcolsep}{2.6pt}
\begin{tabular}{@{}lccccc@{}}
\toprule
Metric & Baseline & \acro & $\Delta$ & 95\,\% CI & $d_z$ \\
\midrule
\multicolumn{6}{@{}l}{\textit{Primary evaluation}} \\
M1 Gherkin syntax$^{*}$ & 0.562 & 0.941 & $+0.378$ & [0.226, 0.530] & 0.79 \\
M2 Parameter plaus. & 0.989 & 0.971 & $-0.018$ & [-0.051, 0.016] & -0.20 \\
M3 ISO 29119 struct.$^{*}$ & 0.810 & 0.892 & $+0.083$ & [0.045, 0.120] & 0.70 \\
\addlinespace[1pt]
\quad{\itshape conditional on parsing} & 0.938 & 0.965 & $+0.027$ & --- & --- \\
\quad{\itshape files failing to parse} & 16/40 & 1/40 & --- & --- & --- \\
\quad{\itshape stating a checkable value} & 30/40 & 39/40 & --- & --- & --- \\
\addlinespace[2pt]
M4 Retrieval ground. & (0) & 0.550 & --- & --- & --- \\
M6 Incident traceab. & (0) & 0.650 & --- & --- & --- \\
\midrule
\multicolumn{6}{@{}l}{\textit{Ablation}: baseline / retrieval-only / full} \\
M3 ISO 29119 struct. & \multicolumn{5}{c}{0.860 / 0.970 / 0.965} \\
M4 Retrieval ground. & \multicolumn{5}{c}{(0) / 0.500 / 0.433} \\
M6 Incident traceab. & \multicolumn{5}{c}{(0) / 0.150 / 0.200} \\
\bottomrule
\end{tabular}
\\[2pt]
\raggedright\scriptsize $^{*}$Significant under Holm--Bonferroni. The conditional rows separate the parse effect on M1 from scenario quality. M2 excludes scenarios that state no numeric parameter (10 baseline, 1 \acro), so the M2 row is computed over the 29 prompts where both outputs state one. Intervals and $d_z$ summarize the paired differences parametrically; significance is decided by the rank test.
\vspace{-2em}
\end{table}

%% file: sections/04_RQ2.tex
\subsection{RQ2: Ablation Study}

To separate retrieval from the critic, we ran a three-condition ablation (baseline, retrieval-only, full) on a stratified 20-prompt subset, end-to-end with \texttt{gpt-4o-mini} as generator and \texttt{gpt-4o} as judge (cf.~lower part of \citetab{main}).
Retrieval-only, which also adds the system prompt of the Generator, raises M3
from 0.860 to 0.970 (Cohen's $d=2.26$, significant under Holm's correction across
twelve tests) and reaches an M4 grounding of 0.500, where the baseline is assigned zero.
 Because the system prompt is part of this condition, the gain cannot be attributed to retrieval alone. Adding the Auto-Critic has no detectable effect: no retrieval-only vs.\ full
comparison is significant, and all effect sizes are small (absolute Cohen's $d$ at most 0.20).

The ablation is limited by its small sample ($n=20$), metrics close to or at their maximum of 1 (M1 about 0.98 across conditions, M2 up to 1.00, M3 up to 0.97), and the different model family used in RQ1. With the replication below, we address the sample size and the model family.

\textbf{Replication with an instruction-optimized baseline:}
We repeated the ablation on all 40 prompts with the primary-evaluation models, and further added an \emph{instruction-optimized} single-shot condition. 
It adds task-independent output instructions (emit only a valid feature file, no fences, the required structure, and checkable parameters) and is told not to invent provenance. It has no corpus, tools, or critic. The retrieval conditions run in a separate harness written for this replication, with condensed generator and critic prompts (same seven categories and three-pass cap) instead of the pipeline's own prompts.  The harness replays each prompt's stored retrieval context, holding retrieval constant across conditions and runs. It constructs its generator and critic prompts directly rather than invoking the production agent nodes and prompt templates, so the replication does not measure \acro as built: the harness critic passes 32.5--40\,\% of first drafts, against 87.5\,\% in RQ1.
 Each of the four conditions was run twice on all 40 prompts (160 scored artifacts per run), and we analyze per-prompt means over both runs.


\input{tables/replication}

\citetab{replication} reports per-prompt means over both runs. The instruction-optimized prompt raises M1 from 0.823 to 0.986, the only one of the six pre-specified comparisons (naive vs.\ optimized on M1, optimized vs.\ retrieval-only on M3, and retrieval-only vs.\ full on M1--M4) that survives Holm's correction ($p=0.0029$, adjusted $p=0.017$, rank-biserial $r_{\mathrm{rb}}=0.87$); the full condition scores 0.981. On M3, the optimized prompt and both retrieval conditions lie within one pp (0.843--0.850), and optimized vs.\ retrieval-only is not significant ($p=0.55$).

Prompting alone thus reaches the full syntax score (full minus optimized, 95\,\% CIs: M1 $-0.005$ $[-0.018, 0.008]$, M3 $-0.002$ $[-0.033, 0.028]$), and the condensed-prompt retrieval conditions do not exceed it on M3. We did not test equivalence, and retrieval is not tested under the optimized instructions, so the data show no detectable advantage of retrieval on M1 and M3, not that none exists. Retrieval-only reaches grounding 0.689 and traceability 0.600, although no retrieval-condition scenario in either run cites a source explicitly. No retrieval-only vs.\ full comparison survives correction; the critic's positive M4
difference (two-run $p=0.017$, per run 0.30 and 0.033, Holm-adjusted 0.084) comes closest.
Absolute levels differ from the primary evaluation despite identical models (e.g., naive M1 0.823
vs.\ 0.562; the primary evaluation reached Gemini through Google's \texttt{google.generativeai} SDK and the replication through OpenRouter, and we did not isolate the cause), so we compare conditions only
within an experiment.

\textbf{Critic behavior in the trajectories:}
To further investigate why the critic adds no detectable benefit, we analyzed the
replication's full-condition trajectories (80 trajectories over both runs, each reviewed by the harness critic).
Of these, 41 use all three passes and 31 of them still fail. Two of the critic's seven categories have an independent oracle. On Gherkin syntax, all 80 first drafts parse; of the 14 that miss an M1 criterion, nine do so only because M1 ignores \texttt{Background} steps and five repeat When/Then, which the parser accepts, so the critic has no syntax error to flag.
On parameters, the critic detects 8 of the 13 problems found by the parameter checker and repairs 3, but also raises parameter issues on 64\,\% of drafts in which the checker finds none. Most of its first-pass issues (181 of 291) concern completeness or style, for which we have no independent oracle.
The critic thus raises parameter issues at almost the same rate in drafts with and without a checker-found problem (62\,\% vs.\ 64\,\%), which is consistent with its lack of a detectable benefit.

\noindent\textbf{Answering RQ2,} retrieval adds what single-shot generation cannot provide, namely grounding (M4) and traceability (M6). An instruction-optimized single-shot prompt also reaches the full system's syntax and structure scores, however, without retrieval (no detectable difference on M1 and M3). The Auto-Critic shows no detectable benefit in either experiment; its positive grounding difference in the replication does not survive Holm's correction.

%% file: tables/replication.tex
\begin{table}[t]
\caption{Replication with an instruction-optimized baseline (\texttt{gemini-2.5-flash},
per-prompt means over two runs, $n=40$ prompts; retrieval conditions with condensed agent
prompts). M4 and M6 are undefined without retrieval (---).}
\label{tab:replication}
\centering\scriptsize
\setlength{\tabcolsep}{4pt}
\begin{tabular}{p{2.5cm}R{1.2cm}R{1.2cm}R{1.2cm}R{1.2cm}c@{}}
\toprule
Condition & M1 & M3 & M4 & M6 \\
\midrule
naive & 0.823 & 0.799 & --- & --- \\
optimized & 0.986 & 0.850 & --- & --- \\
retrieval-only & 0.975 & 0.843 & 0.689 & 0.600 \\
full & 0.981 & 0.848 & 0.760 & 0.688 \\
\bottomrule
\end{tabular}
\end{table}

%% file: sections/04_RQ3.tex
\subsection{RQ3: Adapting \acro to a Second Domain}
\label{sec:transfer}

To assess the modularity and generalizability of \acro, we applied it, in a first proof of concept, to a second domain: \fs technical scrutineering.

This describes the pre-competition inspection in which officials check a student-built car against the competition rules.
In particular, we test the modularity requirement of the original design: \emph{knowledge bases and agents must be independently replaceable without modifying orchestration or agent code}. The domain suits this test for three reasons. First, it shares the core need of the sUAS case: a team must cite the applicable rule, so answers must be traceable to their sources. 
Second, it differs materially, as rules are prescriptive rather than descriptive, provisions carry checkable identifiers (e.g., \texttt{EV 6.1.2}), and teams supply untrusted documents.
Third, one author is a member of a Formula Student team providing domain expertise to judge the result. 
We parsed the 2026 ruleset~\cite{FSG2026rules} into 1,586 provisions and the official inspection sheets into 390 checks.

We limited the application of our framework to the electrical safety chain of electric cars. For this, we implemented a new parser that extracts provision identifiers and cross-references. 
Rules, check items, and eight synthetic team documents share one typed index, with team documents in a separate, untrusted partition. 
The workflow builder now receives the retriever, a citation validator (which checks every cited identifier before each critic call), and the model as parameters. 
The results are rule-cited answers, scrutineering questions, and document-review findings. 
It supports, but does not replace the team's expertise and human judgment. As in the sUAS system, we used \texttt{gemini-2.5-flash}, called retrieval in-process rather than through its MCP server, and auto-approved the human gate.

\textbf{Results:} 
The requirement was met only in part. Its strict form (the orchestration code stays byte-identical while knowledge and agents are replaced) failed: the original workflow was hard-wired to its drone-specific components, so we had to re-express and adapt it for the new domain.  Besides this limitation, reuse was largely possible: 12 of the 21 sUAS modules are imported unchanged. The workflow has the same nodes, edges, and conditional targets (compared by abstract syntax tree, AST), and the routing predicates and core infrastructure modules are reused unchanged.  The critic's categories, a closed \texttt{Literal} type, and the sUAS clause chunker had to be replaced rather than configured.

The adapted system works, and the new parser returns a rule identifier in all 136 retrieval test cases (none with the sUAS chunker), and 0.95--0.97 of the identifiers it cites are valid for the season and vehicle class over three runs. 
Whether the cited provisions support the statements they are attached to could not be measured reliably (annotator $\kappa=0.10$--$0.28$), and compliance of the actual vehicle was not assessed.

\noindent\textbf{Answering RQ3,} adapting \acro to a second domain required new knowledge bases, and additional implementation (a new chunker and critic categories, a citation validator, and a re-expressed orchestrator). 
The workflow design and infrastructure could be applied unchanged. The modularity requirement therefore largely holds, but not in the strict sense of unchanged orchestration code.

%% file: sections/05_discussion.tex
\section{Discussion and Threats to Validity}
\label{sec:discussion}

\subsection{Discussion}

Results from our evaluation are mixed. Against a naive single-shot prompt, \acro improves Gherkin syntax by 37.8 and ISO~29119 structural compliance by 8.3 percentage points, but an instruction-optimized prompt reaches comparable
syntax and ISO scores in the replication.
\acro also grounds scenarios in retrieved context and makes incident traceability possible (M4, M6), which a single-shot baseline cannot provide.
How much this helps remains open: no human annotated the scenarios, a second judge rated 4 instead of 13 of 20 scenarios as traceable, and only 7 of 40 scenarios tag a retrieved incident report (\citesec{eval}).

\textbf{The critic detects poorly:}
Neither the ablation nor the replication (with its condensed critic prompt) detected an effect of the Auto-Critic. 
The main problem is detection: in the replication's trajectories, the critic raises parameter issues about as often in drafts without a checker-found problem as in drafts with one, and readily comments on categories for which no oracle exists, at the cost of a regeneration each time it fires.
Prior work confirms that models refine poorly without reliable external feedback~\cite{Lee2026refinebench}; our replication adds further evidence on which defects such a critic misses. 
A next step is to provide the critic with the existing oracles (Gherkin parser, parameter checker) and to show its other categories to the reviewer only as advisory issues. 
Whether this helps reviewers, and how much effort a mandatory review takes, is part of our future work in a study with human reviewers.

\textbf{Prompting accounts for much of the measured gain:} 
In the replication, an optimized prompt (0.986) matches the full condition (0.981) for M1 (Gherkin-syntax), and ISO~29119 compliance (M3) behaves similarly. This underlines the importance of careful prompt engineering: evaluations of LLM-based test generation should compare against a well-engineered prompt, not a naive one.

\textbf{Opportunities for reusing \acro across domains:}
In the port, most new components concern knowledge: rule-aware parsing, precedence, and citation validation. 
The remaining changes were limited to individual software components (\citesec{transfer}) and the drone-specific signatures of the MCP search tools. 
\acro is a research prototype and the port a first proof of concept. We plan to use the findings to improve the framework. Since no evaluated call crossed the MCP boundary, the port shows that the workflow design and generic infrastructure carried over, not that MCP made the knowledge layer replaceable.

\subsection{Threats to Validity}

\textbf{Internal Validity.} 
The primary comparison combines system prompt, retrieval, critic, and tool layer into a single treatment, so it cannot attribute the effect to a component. 
We therefore conducted an ablation study on a different model family ($n=20$), where the retrieval-only condition also adds the system prompt of the Generator, and conducted a two-run replication on the main evaluation family ($n=40$). 
 The replication, however, differs from the primary run in more than the model family, using condensed agent prompts, a separate harness with replayed retrieval contexts, and another API, and the naive M1 score differs between the two. A direct attribution to individual components thus remains limited and requires further investigation.

\textbf{External Validity.} 
While the main application domain is sUAS testing, the second domain proof of concept in RQ3  provides initial evidence that \acro can be applied to different domains.
However, this does not establish generalizability of our framework.  The second domain covers one ruleset, scoped to the electrical safety chain, with synthetic team documents. The primary evaluation and the replication use one generator family and a primary judge from the same family on 40 author-written prompts, and no frontier model was tested as generator or critic. Further instantiations, e.g., for shop-floor robots, are needed to claim generalizability.

\textbf{Construct Validity.}
Our metrics address scenario quality, but not bug-finding effectiveness, since scenarios are not executed in a simulator.  
We leave this to future work (\citesec{conclusion}). 
To limit reliance on LLM judges, M1 and M2 use deterministic checks; only M3, M4, and M6 are judged, and no human has validated these scores. Scenario diversity was not measured, and M6 is a judged match with an incident pattern, not a resolved citation.
The corpus behind M4 includes the author-written \textit{AirSim} reference and fallback incident narratives, the rules collection holds author-written \textit{Gherkin} guidance overlapping the M3 criteria, and no experiment isolates what a single collection contributes or compares separate collections with one index.

\textbf{Conclusion Validity.} 
With $n=40$ paired prompts, a two-sided paired $t$-test at $\alpha=0.05$ has 80\,\% power for $d_z\ge0.45$ ($d_z\ge0.66$ for the ablation's 20) before multiplicity correction, so smaller effects may have been missed. M4 and M6 have an assigned rather than measured baseline, and absolute levels of the judged metrics are judge-specific (\citesec{eval}), so only differences between measured conditions count as findings.  

%% file: sections/06_relwork.tex
\section{Related Work}
\label{sec:relwork}

\textbf{LLM-based test generation:}
Few-shot prompting reduced Gherkin syntax errors most for weaker
models~\cite{Karpurapu2024} but gave the strongest model in
another study no significant gain~\cite{Fernandes2025}, and industrial users found the generated acceptance tests helpful 95\,\% of the time~\cite{Ferreira2025}. 
The closest such study adds natural-language preprocessing, retrieval of existing step code, and a human reviewer~\cite{Paduraru2025}, however, none grounds generation in external domain knowledge. 
Siddeeq et~al.~\cite{Siddeeq2026gherkin} report full structural validity under constrained generation with barely changed semantic coverage, consistent with our replication.

\textbf{Scenario generation for CPS:}
A roadmap for simulation-based CPS testing identifies the reality gap and the oracle problem as central challenges~\cite{Birchler2025roadmap}. Existing systems generate sUAS test scenarios by model-based testing with reinforcement learning~\cite{Sartaj2024} or improve simulator fidelity directly~\cite{Zhang2024dronewis}; scenario-based field-testing methods exist, but their scenarios are written by hand~\cite{Vierhauser_2024}. 
Related work generates simulation configurations for sUAS with a multi-agent LLM framework that retrieves incident reports, regenerates on rule-validator errors, includes human review, and runs missions in simulation~\cite{Duvvuru_2025}. 
\acro shares with this framework incident retrieval, regeneration on reported errors, and human review, but uses an LLM critic instead of a rule validator, runs no missions, adds BDD output and an audit of its critic, and is ported to a second domain. Retrieving reports at generation time lets claims be checked against them; we did not compare this with combinatorial testing of risk factors from incidents.

\textbf{Grounding and agent architectures:}
Retrieval augmentation is a common response to unfaithful generation~\cite{Lewis2020rag,Huang2025hallucination}. AutoGen~\cite{Wu2023autogen} 
uses role separation, and Self-Refine~\cite{Madaan2023selfrefine} and Reflexion~\cite{Shinn2023reflexion} establish the generate--critique loop. 
AutoGen treats human involvement as an optional override; we make it a required gate and give the critic retrieved reference knowledge (cf.~\citesec{approach}), but no oracle output in its seven categories, which \citesec{discussion} relates to its poor detection.

\textbf{Regulatory grounding and architectural transfer:}
The second domain connects to compliance test generation~\cite{Xue2026raft} and safety assistant~\cite{Immordino2026uas}.

%% file: sections/07_conclusion.tex
\section{Conclusion}
\label{sec:conclusion}

\acro organizes BDD scenario generation for sUAS as cooperating agents. A Generator and an Auto-Critic use knowledge retrieved from four separately indexed collections, and by design every scenario must pass a human gate. We evaluated only the automated part, as our experiments auto-approved this gate and no evaluated call crossed the MCP boundary.
Against a naive prompt, \acro improves Gherkin syntax and ISO~29119 structural compliance, and an LLM judge finds 0.550 of a scenario's factual claims grounded in the retrieved context, although only 7 of 40 scenarios tag a retrieved incident (RQ1). Based on our experiments, we draw three lessons. First, an instruction-optimized prompt also achieves the syntax and structure gains (RQ2), and much of the syntax gain reflects output format. Second, the Auto-Critic adds no detectable improvement in either of our experiments (RQ2).
Finally, the port to \fs scrutineering preserved the workflow and core infrastructure, but required some adjustments to the orchestration code (RQ3). As part of our future work, we plan to provide the critic with the existing oracles, repeat the ablation with the original implementation, more prompts, and stronger models, evaluate the human gate in a study with real reviewers, and execute the generated scenarios in simulation to assess whether they reveal faults.

%% file: sections/08_acknowledgements.tex

\vspace{.5em}
\noindent\textbf{Acknowledgments:} The first two authors contributed equally to this work.

\vspace{.5em}
\noindent\textbf{Data availability:} The artifact at \url{https://github.com/DukeLuc3010/aeriscalus-artifact} contains prompts, judge rubrics, evaluation records with partly redacted retrieval contexts, and a script recomputing RQ1 and RQ2 results offline.

%% file: refs.bib
@inproceedings{Vierhauser_2021a,
  title = {Hazard analysis for human-on-the-loop interactions in {sUAS} systems},
  author = {Vierhauser, Michael and Islam, Md Nafee Al and Agrawal, Ankit and Cleland-Huang, Jane and Mason, James},
  year = {2021},
  booktitle = {Proc. of the 29th ACM Joint Meeting on European Software Engineering Conf. and Symp. on the Foundations of Software Engineering},
  pages = {8--19},
  doi = {10.1145/3468264.3468534}
}

@inproceedings{Vierhauser_2024,
  title = {Scenario-Based Field Testing of Drone Missions},
  author = {Vierhauser, Michael and Meixner, Kristof and Biffl, Stefan},
  year = {2024},
  booktitle = {Proc. of the 50th Euromicro Conf. on Software Engineering and Advanced Applications},
  pages = {10--17},
  doi = {10.1109/SEAA64295.2024.00012}
}

@book{smart2023bdd,
  title = {{BDD} in Action: Behavior-driven development for the whole software lifecycle},
  author = {Smart, John Ferguson and Molak, Jan},
  year = {2023},
  edition = {2nd},
  publisher = {Manning Publications},
}

@inproceedings{Duvvuru_2025,
  title = {{LLM}-Agents Driven Automated Simulation Testing and Analysis of small Uncrewed Aerial Systems},
  author = {Duvvuru, Venkata Sai Aswath and Zhang, Bohan and Vierhauser, Michael and Agrawal, Ankit},
  year = {2025},
  booktitle = {Proc. of the 47th IEEE/ACM Int'l Conf. on Software Engineering},
  pages = {385--397},
  doi = {10.1109/ICSE55347.2025.00223}
}

@Article{Karpurapu2024,
  author    = {Shanthi Karpurapu and Sravanthy Myneni and Unnati Nettur and Likhit Sagar Gajja and Dave Burke and Tom Stiehm and Jeffery Payne},
  title     = {Comprehensive Evaluation and Insights Into the Use of Large Language Models in the Automation of Behavior-Driven Development Acceptance Test Formulation},
  journal   = {IEEE Access},
  volume    = {12},
  pages     = {58715--58721},
  year      = {2024},
  doi       = {10.1109/ACCESS.2024.3391815},
}

@inproceedings{Fernandes2025,
  title = {A Comparative Study of {LLMs} for {Gherkin} Generation},
  author = {Fernandes, Hiago and Perkusich, Mirko and Albuquerque, Danyllo and Silva, Izabella and Santos, Danilo F. S. and Gorg{\^o}nio, Kyller and Perkusich, Angelo},
  year = {2025},
  booktitle = {Proc. of the Brazilian Symp. on Software Engineering (SBES)},
  pages = {171--181},
  doi = {10.5753/sbes.2025.9888}
}

@inproceedings{Ferreira2025,
  title = {Acceptance Test Generation with Large Language Models: An Industrial Case Study},
  author = {Ferreira, Margarida and Viegas, Lu{\'\i}s and Faria, Jo{\~a}o Pascoal and Lima, Bruno},
  year = {2025},
  booktitle = {Proc. of the IEEE/ACM Int'l Conf. on Automation of Software Test},
  pages = {1--11},
  doi = {10.1109/AST66626.2025.00007},
  publisher = {IEEE}
}

@inproceedings{Paduraru2025,
  title = {Agentic {AI} for Behavior-Driven Development Testing Using Large Language Models},
  author = {Paduraru, Ciprian and Zavelca, Miruna and Stefanescu, Alin},
  year = {2025},
  booktitle = {Proc. of the 17th Int'l Conf. on Agents and Artificial Intelligence},
  volume = {2},
  pages = {805--815},
  doi = {10.5220/0013374400003890},
  publisher = {SCITEPRESS}
}

@Article{Birchler2025roadmap,
  author    = {Christian Birchler and Sajad Khatiri and Pooja Rani and Timo Kehrer and Sebastiano Panichella},
  title     = {A Roadmap for Simulation-Based Testing of Autonomous Cyber-Physical Systems: Challenges and Future Direction},
  journal   = {ACM Transactions on Software Engineering and Methodology},
  year      = {2025},
  volume    = {34},
  number    = {5},
  pages     = {152:1--152:9},
  publisher = {ACM},
  doi       = {10.1145/3711906},
}

@Article{Sartaj2024,
  author    = {Hassan Sartaj and Asmar Muqeet and Muhammad Zohaib Iqbal and Muhammad Uzair Khan},
  title     = {Automated System-Level Testing of Unmanned Aerial Systems},
  journal   = {Automated Software Engineering},
  year      = {2024},
  volume    = {31},
  number    = {2},
  publisher = {Springer},
  doi       = {10.1007/s10515-024-00462-9},
}

@inproceedings{Zhang2024dronewis,
  title = {{DroneWiS}: Automated Simulation Testing of small Unmanned Aerial System in Realistic Windy Conditions},
  author = {Zhang, Bohan and Agrawal, Ankit},
  year = {2024},
  booktitle = {Proc. of the 39th IEEE/ACM Int'l Conf. on Automated Software Engineering},
  pages = {2358--2361},
  doi = {10.1145/3691620.3695351},
  publisher = {ACM}
}

@InProceedings{Lewis2020rag,
  author    = {Patrick Lewis and Ethan Perez and Aleksandra Piktus and Fabio Petroni and Vladimir Karpukhin and Naman Goyal and Heinrich K\"{u}ttler and Mike Lewis and Yih, Wen-tau and Tim Rockt\"{a}schel and Sebastian Riedel and Douwe Kiela},
  title     = {Retrieval-Augmented Generation for Knowledge-Intensive {NLP} Tasks},
  booktitle = {Advances in Neural Information Processing Systems},
  year      = {2020},
  volume    = {33},
  pages     = {9459--9474},
}

@Article{Huang2025hallucination,
  author    = {Lei Huang and Weijiang Yu and Weitao Ma and Weihong Zhong and Zhangyin Feng and Haotian Wang and Qianglong Chen and Weihua Peng and Xiaocheng Feng and Bing Qin and Ting Liu},
  title     = {A Survey on Hallucination in Large Language Models: Principles, Taxonomy, Challenges, and Open Questions},
  journal   = {ACM Trans. on Information Systems},
  year      = {2025},
  volume    = {43},
  number    = {2},
  pages     = {1--55},
  publisher = {ACM},
  doi       = {10.1145/3703155},
}

@inproceedings{Wu2023autogen,
  title = {{AutoGen}: Enabling Next-Gen {LLM} Applications via Multi-Agent Conversation},
  author = {Wu, Qingyun and Bansal, Gagan and Zhang, Jieyu and Wu, Yiran and Li, Beibin and Zhu, Erkang and Jiang, Li and Zhang, Xiaoyun and Zhang, Shaokun and Liu, Jiale and Awadallah, Ahmed Hassan and White, Ryen W. and Burger, Doug and Wang, Chi},
  year = {2024},
  booktitle = {Proc. of the 1st Conf. on Language Modeling}
}

@InProceedings{Madaan2023selfrefine,
  author    = {Aman Madaan and Niket Tandon and Prakhar Gupta and Skyler Hallinan and Luyu Gao and Sarah Wiegreffe and Uri Alon and Nouha Dziri and Shrimai Prabhumoye and Yiming Yang and Shashank Gupta and Bodhisattwa Prasad Majumder and Katherine Hermann and Sean Welleck and Amir Yazdanbakhsh and Peter Clark},
  title     = {{Self-Refine}: Iterative Refinement with Self-Feedback},
  booktitle = {Advances in Neural Information Processing Systems},
  year      = {2023},
  volume    = {36},
}

@InProceedings{Shinn2023reflexion,
  author    = {Noah Shinn and Federico Cassano and Ashwin Gopinath and Karthik Narasimhan and Shunyu Yao},
  title     = {Reflexion: Language Agents with Verbal Reinforcement Learning},
  booktitle = {Advances in Neural Information Processing Systems},
  year      = {2023},
  volume    = {36},
}

@inproceedings{Huang2024selfcorrect,
  title = {Large Language Models Cannot Self-Correct Reasoning Yet},
  author = {Huang, Jie and Chen, Xinyun and Mishra, Swaroop and Zheng, Huaixiu Steven and Yu, Adams Wei and Song, Xinying and Zhou, Denny},
  year = {2024},
  booktitle = {Proc. of the Int'l Conf. on Learning Representations}
}

@Misc{Anthropic2024mcp,
  author       = {{Anthropic}},
  title        = {{MCP} Specification},
  howpublished = {\url{https://modelcontextprotocol.io/specification}},
  year         = {2024},
  note         = {{Last Accessed 2026-11-01}},
}

@InProceedings{Shah2018airsim,
  author    = {Shital Shah and Debadeepta Dey and Chris Lovett and Ashish Kapoor},
  title     = {{AirSim}: High-Fidelity Visual and Physical Simulation for Autonomous Vehicles},
  booktitle = {Field and Service Robotics},
  year      = {2018},
  pages     = {621--635},
  publisher = {Springer},
  doi       = {10.1007/978-3-319-67361-5_40},
}

@Misc{ISO29119,
  author       = {{ISO/IEC/IEEE}},
  title        = {{ISO/IEC/IEEE} 29119 --- Software and Systems Engineering --- Software Testing},
  howpublished = {International Organization for Standardization},
  year         = {2021--2024},
}

@Misc{Gherkin2024spec,
  author       = {{The Cucumber Open Source Project}},
  title        = {Gherkin Reference},
  howpublished = {\url{https://cucumber.io/docs/gherkin/reference/}},
  year         = {2024},
  note         = {{Last Accessed 2026-11-01}}
}

@Article{Comanici2025gemini,
  author    = {Gheorghe Comanici and Eric Bieber and Mike Schaekermann and Ice Pasupat and Noveen Sachdeva and others},
  title     = {Gemini 2.5: Pushing the Frontier with Advanced Reasoning, Multimodality, Long Context, and Next Generation Agentic Capabilities},
  journal   = {arXiv preprint arXiv:2507.06261},
  year      = {2025},
}

@Misc{NTSB,
  author       = {{National Transportation Safety Board}},
  title        = {{Aviation Investigation Search}},
  howpublished = {\url{https://www.ntsb.gov/Pages/AviationQueryV2.aspx}},
  year         = {2026},
  note         = {Last Accessed 2026-11-01},
}

@Misc{FAA2025accidents,
  author       = {{Federal Aviation Administration}},
  title        = {Accident \& Incident Data},
  howpublished = {\url{https://www.faa.gov/data_research/accident_incident}},
  year         = {2025},
note         = {Last Accessed 2026-11-01},
}

@Misc{UKAAIB,
  author       = {{UK Air Accidents Investigation Branch}},
  title        = {{AAIB Reports -- Unmanned Aircraft Systems}},
  howpublished = {\url{https://www.gov.uk/aaib-reports?keywords=UAS}},
  year         = {2025},
  note         = {{Last Accessed 2026-11-01}},
}

@Misc{AAIB2020m600,
  author       = {{Air Accidents Investigation Branch}},
  title        = {{AAIB Bulletin} 7/2020: {DJI} {M600} {Pro} ({UAS}), {AAIB}-26314},
  year         = {2020},
}

@Misc{NASAASRS,
  author       = {{NASA}},
  title        = {{Aviation Safety Reporting System (ASRS)}},
  howpublished = {\url{https://asrs.arc.nasa.gov}},
  year         = {2025},
 note         = {{Last Accessed 2026-11-01}},
}

@Misc{FSG2026rules,
  author       = {{Formula Student Germany}},
  title        = {{Formula Student} Rules 2026, Version 1.1},
  year         = {2025},
  howpublished = {\url{https://www.formulastudent.de/fileadmin/user_upload/all/2026/rules/FS-Rules_2026_v1.1.pdf}},
  note         = {{Last Accessed 2026-11-01}},
}

@Article{Xue2026raft,
  author  = {Zhiyi Xue and Xiaohong Chen and Min Zhang},
  title   = {Explicating Tacit Regulatory Knowledge from {LLMs} to Auto-Formalize Requirements for Compliance Test Case Generation},
  journal = {arXiv preprint arXiv:2601.09762},
  year    = {2026},
}

@Article{Immordino2026uas,
  author  = {Gabriele Immordino and Andrea Vaiuso and Marcello Righi},
  title   = {A Retrieval-Augmented Language Assistant for Unmanned Aircraft Safety Assessment and Regulatory Compliance},
  journal = {arXiv preprint arXiv:2603.09999},
  year    = {2026},
}

@inproceedings{Lee2026refinebench,
  title = {{RefineBench}: Evaluating Refinement Capability of Language Models via Checklists},
  author = {Lee, Young-Jun and Kim, Seungone and Lee, Byung-Kwan and Moon, Minkyeong and Hwang, Yechan and Kim, Jong Myoung and Neubig, Graham and Welleck, Sean and Choi, Ho-Jin},
  year = {2026},
  booktitle = {Proc. of the Int'l Conf. on Learning Representations}
}

@InProceedings{Siddeeq2026gherkin,
  author       = {Shahbaz Siddeeq and Mateen Abbasi and Jussi Rasku and Zheying Zhang and Fran\c{c}ois Christophe and Tommi Mikkonen and Pekka Abrahamsson},
  title        = {Epic-Organized vs Requirement-Aligned {Gherkin}: An Empirical Evaluation of {LLM}-Based Acceptance Criteria Generation},
  booktitle    = {Software Engineering of Emerging Techn.},
  pages        = {85--100},
  publisher    = {Springer},
  year         = {2026},
  doi          = {10.1007/978-3-032-39766-9_4},
}

@inproceedings{agrawal2024coupled,
  title = {Coupled requirements-driven testing of {CPS}: From simulation to reality},
  author = {Agrawal, Ankit and Zech, Philipp and Vierhauser, Michael},
  year = {2024},
  booktitle = {Proc. of the 32nd Int'l Requirements Engineering Conf.},
  pages = {337--344},
  organization = {IEEE},
  doi = {10.1109/RE59067.2024.00040}
}

@Misc{NTSB2017statenisland,
  author       = {{National Transportation Safety Board}},
  title        = {{Aviation Investigation Final Report DCA17IA202: Midair Collision of a DJI Phantom~4 sUAS with a U.S. Army UH-60M, Hoffman Island, NY, September 21, 2017}},
  howpublished = {\url{https://www.ntsb.gov/investigations/Pages/DCA17IA202.aspx}},
  year         = {2017},
  note         = {Last Accessed 2026-11-01},
}

@Misc{ISO21384,
  author       = {{ISO}},
  title        = {{Unmanned aircraft systems --- Part 3: Operational procedures}},
  howpublished = {ISO~21384-3:2023},
  year         = {2023},
}

@Misc{EU2019947,
  author       = {{European Commission}},
  title        = {Commission Implementing Regulation ({EU}) 2019/947 on the Rules and Procedures for the Operation of Unmanned Aircraft},
  howpublished = {Official Journal of the European Union, L 152},
  year         = {2019},
}

@article{Darvish_2018,
  title = {Flexible human\textendash robot cooperation models for assisted shop-floor tasks},
  author = {Darvish, Kourosh and Wanderlingh, Francesco and Bruno, Barbara and Simetti, Enrico and Mastrogiovanni, Fulvio and Casalino, Giuseppe},
  year = {2018},
  journal = {Mechatronics},
  volume = {51},
  pages = {97--114},
  doi = {10.1016/j.mechatronics.2018.03.006}
}

@inproceedings{boonyard_firefighting_2025,
  title = {Firefighting with Drone Assistance: User Needs and Design Considerations for {Thailand}},
  author = {Boonyard, Chandhawat and Jouffrais, Christophe and Cauchard, Jessica R. and Brock, Anke M.},
  year = {2025},
  booktitle = {Proc. of the 2025 CHI Conf. on Human Factors in Computing Systems},
  pages = {1--18},
  address = {New York, NY, USA},
  isbn = {979-8-4007-1394-1},
  doi = {10.1145/3706598.3714172},
  publisher = {ACM}
}

@article{salvato2021crossing,
  title = {Crossing the reality gap: A survey on sim-to-real transferability of robot controllers in reinforcement learning},
  author = {Salvato, Erica and Fenu, Gianfranco and Medvet, Eric and Pellegrino, Felice Andrea},
  year = {2021},
  journal = {IEEE Access},
  volume = {9},
  doi = {10.1109/ACCESS.2021.3126658},
  publisher = {IEEE}
}
